\documentclass[twocolumn, trackchanges]{aastex702}
\usepackage{graphicx}
\usepackage{natbib}
\usepackage{booktabs}
\usepackage{longtable,booktabs,array}
\usepackage[T1]{fontenc}
\usepackage{amsmath, amsfonts}
\usepackage{amssymb,gensymb}
\usepackage{cases}
\usepackage{mathrsfs}
\usepackage{hyperref} 
\usepackage{pifont}
\usepackage{epstopdf}
\usepackage{xcolor}
\usepackage[all]{hypcap}
\usepackage{tikz}
\usepackage{bm}
\usepackage{multirow}
\usepackage{xspace}
\usepackage{rotating}
\usepackage{CJK}
\usepackage{url}
\usepackage{upgreek}
\usepackage{booktabs}
\usepackage{textcomp}
\usepackage{makecell}
\usepackage{enumitem}
\usepackage{csquotes}
\usepackage{afterpage}
\usepackage{caption}
\usepackage{subcaption}
\usepackage{comment}

\graphicspath{{Roman_log300/}}
\hypersetup{
    colorlinks=true,       
    linkcolor=blue,        
    citecolor=blue,        
    filecolor=magenta,     
    urlcolor=blue          
}

\newcommand{\ha}{H$\alpha$}

\newcommand{\oiii}{[\ion{O}{3}]}

\newcommand{\htwo}{H$_2$}

\newcommand{\romanfull}{\textit{Nancy Grace Roman Space Telescope}}
\newcommand{\romanabbr}{\texttt{Roman}}
\newcommand{\hst}{\texttt{HST}}
\newcommand{\vlt}{\texttt{ESO/VLT}}
\newcommand{\hash}{\texttt{HASH}}

\shorttitle{Galactic Bulge PNe in \textit{Roman} Early Release Data}
\shortauthors{Ritter et al.}

\begin{document}
\linenumbers

\title{Atlas of confirmed Planetary Nebula from the \textit{Nancy Grace Roman Space Telescope Public Data}}

\correspondingauthor{Quentin A. Parker}
\email{quentinp@hku.hk}

\author[orcid=0000-0003-0869-4847]{Andreas Ritter}
\affiliation{Laboratory for Space Research, The University of Hong Kong, Cyberport 4, Hong Kong SAR, P.~R.~China}
\email{azuri.ritter@gmail.com}

\author[0000-0002-2062-0173]{Quentin A. Parker}
\email{quentinp@hku.hk}
\affiliation{Laboratory for Space Research, The University of Hong Kong, Cyberport 4, Hong Kong SAR, P.~R.~China}

\author[orcid=0009-0001-2692-8398]{Zhengjie Tian}
\affiliation{Laboratory for Space Research, The University of Hong Kong, Cyberport 4, Hong Kong SAR, P.~R.~China}
\affiliation{Department of Earth and Planetary Sciences, Faculty of Science, The University of Hong Kong, Hong Kong SAR, P.~R.~China}
\email{zhengjie@connect.hku.hk} 

\author[orcid=0000-0002-3171-5469]{Albert. A. Zijlstra}
\email{albert.zijlstra@manchester.ac.uk}
\affiliation{Jodrell Bank Centre for Astrophysics, Department of Physics \&\ Astronomy, \\ The University of Manchester, Oxford Road, Manchester M13 9PL, U.K.}

\author[orcid=0000-0003-3529-0178]{SeyedAbdolreza Sadjadi}
\affiliation{Laboratory for Space Research, The University of Hong Kong, Cyberport 4, Hong Kong SAR, P.~R.~China}
\email{ssadjadi@hku.hk}

\author[orcid=0000-0001-8922-8391,gname='Partha Sarathi', sname='Pal']{Partha Sarathi Pal}
\affiliation{Laboratory for Space Research, The University of Hong Kong, Cyberport 4, Hong Kong SAR, P.~R.~China}
\affiliation{Institute of Astronomy Space and Earth Science, P177, CIT Road, Scheme-7M, Kolkata, 700054, India}
\email{parthasarathi.pal@gmail.com}

\author[0009-0005-6854-9619]{Haoyang Yuan}
\affiliation{Laboratory for Space Research, The University of Hong Kong, Cyberport 4, Hong Kong SAR, P.~R.~China}
\affiliation{Department of Physics, The University of Hong Kong, Hong Kong SAR, P.~R.~China}
\affiliation{Department of Automation, Tsinghua University, Beijing, P.~R.~China}
\email{yuanaa@connect.hku.hk}

\begin{abstract}
Planetary nebulae (PNe) in the inner Galactic Bulge provide indispensable constraints on late-stage stellar evolution, nucleosynthesis, and the chemical enrichment history of our Galaxy. However, high-fidelity morphological, astrometric and central star studies of this population have been severely impeded by extreme foreground interstellar extinction, intense stellar crowding and the compact nature of PNe towards the Galactic centre due to most residing at $\sim 8$\,kpc. This renders morphological detail and central star identification difficult from ground-based optical surveys. Space-based HST imagery is limited by the single-object target-based nature of the facility. Here, we present the first systematic inventory and morphological reassessment of all confirmed Galactic PNe within the newly released $3\degree\times3\degree$ central Galactic field observed by the \romanfull\ (\romanabbr). Using our definitive Hong Kong/AAO/Strasbourg \ha\ (HASH) PN database as our baseline truth table, we extracted high-resolution optical and near-infrared (NIR) image cutouts for all 76 bona fide PNe within Roman's footprint. We perform comparative analyses against archival \textit{Hubble Space Telescope} (\hst) observations and deep ground-based \vlt\ archival imagery. \romanabbr's combination of wide-field coverage, NIR dust penetration, and sharp spatial resolution ($\sim 0\farcs11$\,pixel$^{-1}$) resolves intricate fine-scale structures, bipolar outflows, and candidate central stars in PNe previously classed as compact or star-like. We provide updated morphological classifications under the standard HASH \texttt{ERBIAS/amprs} scheme, revised major and minor angular dimensions, and refined astrometric centroids and 24 new central star candidate identifications for all Roman visualised PNe. All \romanabbr\ imagery and updated PNe characteristics have been ingested into the public HASH repository.
\end{abstract}

\keywords{
\uat{Planetary nebulae}{1249} --- \uat{Galactic bulge}{2041} --- \uat{Infrared astronomy}{786} --- \uat{Astrometry}{80} --- \uat{Space observatories}{1543} ---
\uat{Astronomy databases}{83}
}
\section{Introduction} 

Planetary nebulae (PNe), ionised, ejected envelopes of gas, represent the brief, 
luminous, late evolutionary phase of low- 
to intermediate-mass stars ($1$--$8\,M_\odot$) as they transition from the asymptotic 
giant branch (AGB) toward the white dwarf cooling track \citep[e.g.,][]{Kwok2000, 
Frew2010}. Within the inner regions of the Milky Way, Galactic Bulge PNe serve as 
vital kinematic and chemical tracers of an ancient, metal-rich stellar population 
\citep{Chiappini2009, Pottasch2015}.

Despite their astrophysical utility, constructing a clean, morphologically well
characterized census of Galactic bulge PNe has remained a persistent observational 
challenge. Ground-based narrow band optical surveys—such as the Macquarie/AAO/Strasbourg 
\ha\ survey \citep[MASH;][]{Parker2006, Miszalski2008}, IPHAS \citep{Drew2005}, and VPHAS+ 
\citep{Drew2014} have revolutionized Galactic PN discovery, yet they remain 
fundamentally limited in the inner Galaxy by heavy, patchy dust obscuration ($A_V$) 
and atmospheric seeing ($\gtrsim 0\farcs8$) limitations. Consequently, a large 
fraction of known Bulge PNe appear in ground-based imagery as barely resolved blobs or 
unresolved, star-like (`S') sources, masking their true physical dimensions,
structure and central star (CSPN) identifications.

The public release of the $3\degree \times 3\degree$ central Galactic survey field, based 
on 60~second exposures per filter from the 2.4~m \romanfull\ (\romanabbr) marks a 
transformative leap forward. Combining a  wide field of view with optical to near-infrared 
(NIR) sensitivity and \hst\ level angular resolution ($\sim 0\farcs11$\,pixel$^{-1}$), 
\romanabbr\ penetrates foreground dust screens while cleanly deblending and resolving 
compact nebulae from the dense stellar nature of the Galactic bulge.

In this paper, we present a straightforward, foundational benchmark catalogue of all 
76 previously confirmed true ("T") Galactic PNe located within this $3\degree \times 
3\degree$ \romanabbr\ footprint. By cross-referencing the Hong Kong/AAO/Strasbourg 
\ha\ (HASH) PN database \citep{Parker2016} and comparing \romanabbr\ imagery directly 
against archival \hst\ and \vlt\ data and other best available ground based imagery, we 
update the morphological classifications, angular diameters, CSPN identifications and 
astrometric centroids for the entire sample that can be visualised. Only 45 of the 
76 confirmed PNe in the \romanabbr\ footprint are detected in the raw imagery in several 
filters that permits false-colour respresentations as shown in Appendix~A. A further 11 
PNe are seen adequately well in only one or two \romanabbr\ filters but sufficient to 
provide morphological information and to measure angular sizes and check for central stars. Overall this gives 
a total of 74\% PNe detections in \romanabbr.\ ~Those that remain undetected are because many Galactic bulge 
PNe were found from a ground based deep, far red, narrow band [SIII] 9532\AA~survey by 
\citet{Jacoby2004}, whilst \romanabbr\ lacks the narrow-band filters which are optimal for 
PN imaging. Nevertheless this work clearly demonstrates the power, utility and reach of the 
\romanabbr\ wide field imager (WFI) and its optical and NIR filter set for characterising detected, 
resolved nebular sources.

\section{Data and Sample Selection} \label{sec:data}

\subsection{The HASH Baseline Sample} \label{subsec:hash}
\begin{figure}[ht!]
\centering
\includegraphics[width=\columnwidth]{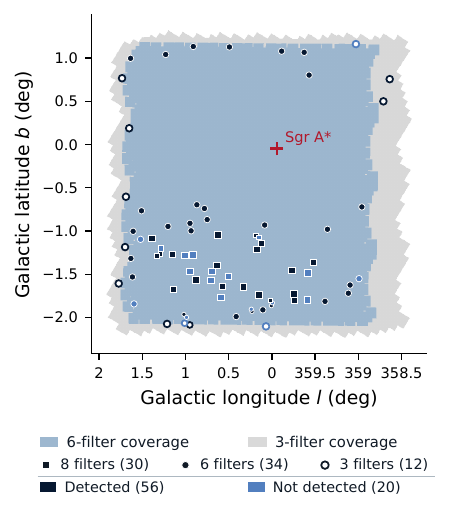}
\caption{Distribution of 76 HASH PNe within the Roman footprint. Blue and grey shading denote six- and three-filter coverage. Squares, filled and open circles indicate eight, six and three filters, respectively. Dark blue symbols mark the 56 detected PNe (45 in Atlas A and 11 in Atlas B), while light blue symbols mark the 20 non-detections. The red cross marks Sgr~A$^{*}$.}
\label{fig:roman_footprint}
\end{figure}

To ensure a rigorous and uncontaminated baseline, we queried the definitive HASH PN 
database\footnote{\url{http://hashpn.space}} \citep{Parker2016} for all catalogued objects 
lying within the exact celestial boundaries of the $3\degree \times 3\degree$ \romanabbr\ 
public release mosaic of the Galactic centre. We restricted our selection only to objects 
classified as ``True'' (\texttt{T}) PNe, i.e. those with robust spectroscopic and multi-wavelength confirmation while excluding ``Likely'' (\texttt{L}) or ``Possible'' 
(\texttt{P}) candidates at this stage, following \citet{Parker2006} and 
\citet{Parker2022}. This yields a pure baseline sample of $N = 76$ bona-fide Galactic 
bulge PNe. Their location in the \romanabbr\ footprint is shown in Fig. 
\ref{fig:roman_footprint}, colour coded by the number of \romanabbr\ filters available for each. 

\subsection{\textit{Nancy Grace Roman} Public Imagery} \label{subsec:roman_data}
We retrieved the calibrated Level-2/Level-3 Wide Field Instrument (WFI) image mosaics 
covering the central $3\degree \times 3\degree$ region from the Mikulski Archive for 
Space Telescopes (MAST). Fig.\,2 provides the filter band-pass of all the \romanabbr\ WFI 
camera filters together with the locations of the strongest PNe emission lines sampled. 
F062 is the only optical \romanabbr\ filter, centered at 0.620 $\mu$m (620 nm) with a wide 
bandpass of 0.480–0.760 $\mu$m. It corresponds approximately to the astronomical R (red) 
band, though its short-wavelength edge reaches down into blue-green visible light. It  
covers the strong [OIII] PNe emission lines in the blue up to the strong [NII], H$\alpha$ 
and weaker [SII] lines in the red. The full WFI filter set spans optical F062 plus one wide 
NIR filter F146 (comprising the Y+J+H bands) and six narrower NIR filters F087, F106, F128, 
F158, F184 and F213. These all provide sub-arcsecond spatial sampling across the $0.48$-
-$2.3\,\mu$m regime. 

\begin{figure*}[htp!]
\centering
\includegraphics[width=1.0\linewidth]{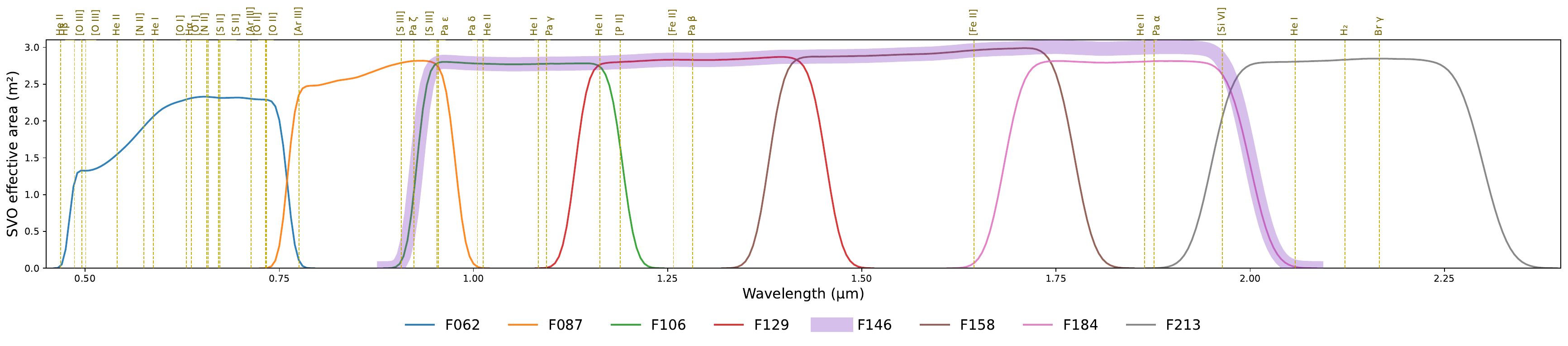}
\caption{The complete \romanabbr\ WFI filter set and bandpasses with the locations on the most prominent optical and NIR PNe emission lines marked. The broad F146 NIR filter is shown in a thick but transparent purple trace.}
\label{roman_filters}
\end{figure*}

\subsection{Archival \hst\ and ESO VLT comparison Imagery} \label{subsec:ancillary}
To contextualize the \romanabbr\ image fidelity and quality against the best previous available imagery 
and to explore the morphological detail and identifications now possible, we queried both the Hubble 
Legacy Archive (HLA) and the ESO Science Archive Facility for images of any PNe within the \romanabbr\ 
footprint. This was also supplemented by the new Euclid data available.
\begin{itemize}
    \item \textbf{\hst\ Subset:} A subset of 29 of our Bulge PNe HASH sample already possesses existing 
    high-resolution archival imaging from WFPC2 or WFC3 (primarily in F656N \ha, F502N \oiii, or NIR 
    F160W filters). These serve as our gold-standard space-based benchmark.
    \item \textbf{ESO VLT Subset:} For the broader sample lacking \hst\ coverage, we extracted deep 
    ground-based narrowband and broadband imagery from VLT instruments (including FORS2, HAWK-I), 
    as state of the
    art imagery from the ground.
\end{itemize}

\section{Methodology} \label{sec:methods}

\subsection{Image Extraction and Composite Generation} \label{subsec:stamps}
For every HASH PN in the footprint, we extracted $30'' \times 30''$ (or $60'' \times 
60''$ for more extended objects) multi-band cutouts centered on the catalogued HASH 
coordinates. Both logarithmic and arcsinh intensity stretches were applied to construct 
RGB false-color composites, enabling simultaneous inspection of bright, compact inner 
cores and faint outer halos or jets/ansae.

\subsection{HASH Morphological Reclassification} \label{subsec:morph}
Each PN was independently examined and classified by at least three experienced 
classifiers (including QAP) following the established HASH morphological taxonomy 
\citep{Parker2006, Parker2016}. A consensus morphological class was then used, an 
admittedly subjective process for a 2-D projected image of a 3-D object. The PNe 
are first assigned one of the six primary morphological classes:
\begin{description}
    \item[\textbf{E}] Elliptical
    \item[\textbf{R}] Round
    \item[\textbf{B}] Bipolar
    \item[\textbf{I}] Irregular
    \item[\textbf{A}] Asymmetric
    \item[\textbf{S}] Compact or barely resolved (star-like) in available imagery
\end{description}
These primary classes are then supplemented by standard lower-case sub-classifiers where 
possible. These denote finer-scale morphological features: \textbf{a} (one-sided 
enhancement/asymmetry), \textbf{m} (multiple shells or external structure), \textbf{p} 
(point symmetry), \textbf{r} (ring structure/annulus), and \textbf{s} (resolved internal 
structure).

\subsection{Astrometry, Angular Dimensions, and CSPNe} \label{subsec:astrometry}
Using \romanabbr's superior PSF, we re-measured the geometric centroids of each nebula, 
correcting offsets and faint structure omissions caused by field-star blending in lower-
resolution and less sensitive surveys. The major 
angular diameters ($a$), minor angular diameters ($b$) (in arcseconds) and position 
angles (PA, measured East of the North) were freshly determined by fitting ellipses to 
the outermost detectable nebular contours above the background $3\sigma$ level of the local 
sky. Finally, the geometric centers across the bluest available WFI filters 
(e.g., F106) were inspected to confirm or, where possible, identify, candidate PNe central stars 
(CSPNe), including refinements to their J2000 equatorial positions. All these updated re-measured 
\romanabbr\ based characteristics have been ingested into HASH. 

\section{Results: The \textit{Roman} Galactic Bulge PNe Atlas} \label{sec:results}
\subsection{Master Catalogue Overview} \label{subsec:catalogue}
Table~\ref{tab:romanPNe_landscape} presents the complete census of confirmed Galactic PNe 
identified in the $3\degree \times 3\degree$ \romanabbr\ dataset. For each object, we 
list: i) the official HASH identifier; ii) PNG number; iii) common designation; iv) updated J2000 
coordinates; v) updated major and minor angular dimensions; an estimated J2000 equatorial 
position angle from North towards East; vi) updated or new J2000 CSPN coordinates; vii) previous versus 
revised HASH morphological classifications, and finally any pertinent notes.



\subsection{Updated morphological Classifications from newly resolved structures in \romanabbr\ 
imagery} \label{subsec:migration}

A primary outcome of this new \romanabbr\ census is the dramatic reduction in ``Star-like'' 
(\texttt{S}) HASH classifications for many current compact PNe in HASH within the \romanabbr\ survey 
footprint. Objects previously unresolved/barely resolved in the SHS \citep{Parker2005B} or VPHAS+ 
\citep{Drew2005} ground based $H\alpha$ surveys used for most PNe discoveries listed in HASH, with 
angular diameters $<2''$, routinely resolve in \romanabbr\ imagery into distinct Round (\texttt{R}), 
Elliptical (\texttt{E}) shells or compact Bipolar (\texttt{B}) outflows with well-defined equatorial 
waists. Furthermore, even where the basic morphological type was already evident in previously available 
best HASH imagery, the improved resolution for many PNe lacking previous HST or VLT higher resolution 
imagery, permitted  additional `sparm' sub-classifiers to be added.

\subsection{Direct Benchmarking: \textit{Roman} versus \hst\, \textit{Euclid} and VLT imagery} 
\label{subsec:benchmarking}
The raw telescope main mirror diameters and optics for the space based \romanabbr\ \textit{2.4~m}, 
\textit{HST  2.4~m}, \textit{Euclid 1.4~m}  telescopes of course drives the  angular 
resolution possible as a function of imaged wavelength. The sensitivity to emission-line objects such as 
PNe and their contrast to background field stars also depends on the filters. Narrow-band filters centred 
on H$\alpha$ or [O III] are best for the nebula (but not for the central stars). However, these filters 
are rarely available in archival data. Broadband filters which cover these lines (R, B and their 
equivalents) are the best alternative.  

Direct, actual equivalent image comparisons  show the combined effect well. Figure~\ref{fig:allpanel} 
illustrates direct image comparisons across the best previously available 
space and ground based optical imaging facilities for 6 PNe of various types and angular sizes.  The 
exposure times for each instrument and filter are given in Table~\ref{tab:roman-euclid-hst-vlt}.

For the first AL 2-Q (HASH-31) PN, only broadband filters are available. The \romanabbr\ F062 and F087 
filter images compare well with the \hst\ 606W filter image and \textit{Euclid} visible image 
equivalents, in terms of stellar PSF and resolved nebular detail. The \hst\ 606W filter yields the 
best resolution, followed by \romanabbr. The resolution of \textit{Euclid} is a bit less. The 
\hst\ 814W shows the PN only faintly, due to its wavelength coverage.  The \romanabbr\ F129 and 
F158 also have difficulty picking up the PN, again for a lack of emission lines in their wavelength 
regions (Fig. \ref{roman_filters}). All three space-based instruments show the elliptical shell well, but 
the one-sided halo structure is seen only in the three optical filters which cover H$\alpha$ and [N II].  
The ESO VLT FORS2 and VIMOS imagery has much poorer stellar PSFs making clear CPSN identification 
difficult, while the nebular details, though broadly equivalent, are much less sharp. The PN is around 5 
arcsec in diameter: ground-based images commonly provide only limited morphological information at this 
scale.

The second PN, Bl 3-15(HASH-35), is faint, compact and located in a very crowded region. This is a challenge and the PN is not easily visible in most of the images. \hst\ F606W fares best and reveals a beautiful compact bipolar ouflow. This is also clearly visible in \romanabbr\ F062, albeit not as well as in \text{HST} due to the angular resolution. Euclid-VIS just picks up the structure. VLT-FORS2 shows the PN very well against the field (due to the use of a narrow-band filter) but shows no structure. Some of the \romanabbr\ filters show a striping artefact effect.

The third PN, Sa 3-90 (HASH-45) is smaller, beautifully regular and appears brighter. It is seen well in 
all images except \hst\ 814W, and the star is easily separated from the compact nebula.  The best 
visibility of the nebula is in the \romanabbr\ F062, F087, F184 and F213 filters, which cover 
respectively H$\alpha$, [S III], Pa$\alpha$ and Br$\gamma$. The ground-based images detect the PN well 
but have much lower resolution. 

This pattern repeats for the fourth PNe in Fig. \ref{fig:allpanel}, Sa 3-92 (HASH-54). The central star is 
difficult to identify but appears to be visible only in the \hst\ F606E filter.

JaSt 95 (HASH-59) has very low surface brightness in a crowded region. Here \hst\ wins out for 
resolution. The VLT images for this PN are taken through narrow-band filters and show the nebula well, 
but the star in the FORS-2 image is probably not the correct central star. The \romanabbr\ F087 image 
shows notable striping but the PN remains identifiable.

JaSt 73 (HASH-4214) is a compact PN seen against a brighter central star. All images show it well but VLT-FORS2 does not detect the structure. The lower resolution of EUCLID-VIS is notable but the basic structure can still be discerned.


For the 29 PNe in the \romanabbr\ footprint with archival \hst\ observations, \romanabbr\ 
well reproduces the fine-scale structural fidelity of \hst\ but does not quite match the best resolution. 
The \romanabbr\ infrared bands which cover hydrogen emission lines also show the PNe well. The F213 
filter also covers H$_2$ emission which is seen in some PNe \citep{Kastner1996, Gledhill2018, Mari2025}
and so may pick up some molecular emission. However, none of the images in Fig. \ref{fig:allpanel} show 
indications for a different morphology in this filter.  This filter may also detect hot dust, but such hot dust is 
uncommon in PNe (and more typical of symbiotic systems) and the common cooler dust emits at longer 
wavelengths.

Compared against archival 8~m telescope ground based \vlt\ imagery, 
\romanabbr\ also routinely separates closely blended foreground Galactic bulge stars from true 
nebular knots, preventing erroneous asymmetric (\texttt{A}) or irregular (\texttt{I}) 
classifications. 

In summary, the HST wins overall in terms of evident morphological fine detail and resolution 
but both the \romanabbr\ and  \textit{Euclid} imagery are broadly comparable with the HST and of course 
have the major advantage of extensive survey wide field coverage and not object-by-object targeted 
observations as necessary with the HST.

\begin{figure*}[htbp!]
\centering
\includegraphics[width=\textwidth]{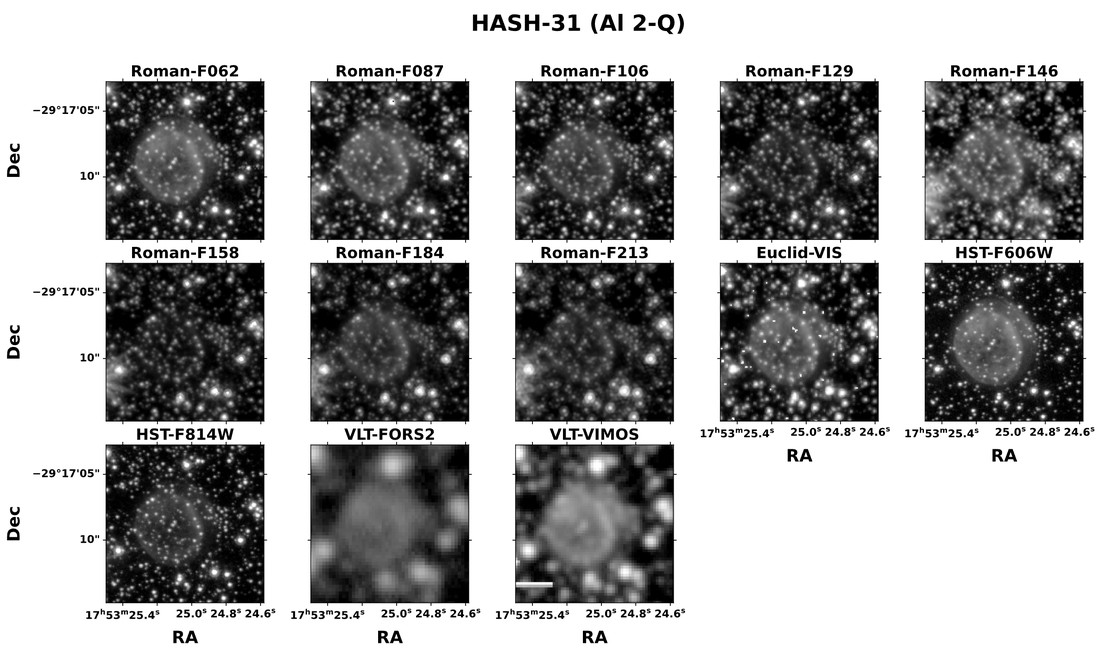}
\includegraphics[width=\textwidth]{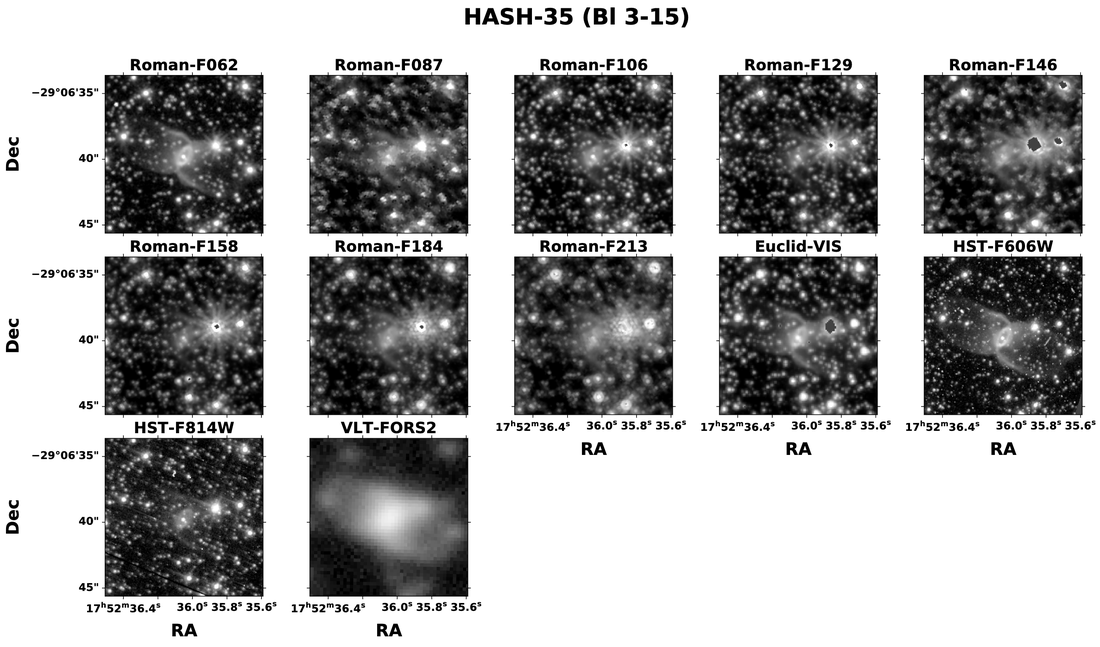}
\caption{Comparison of \hash~PNe as seen with different instruments and filters.}
\label{fig:allpanel}
\end{figure*}

\begin{figure*}[htbp!]
\ContinuedFloat
\centering
\includegraphics[width=\textwidth]{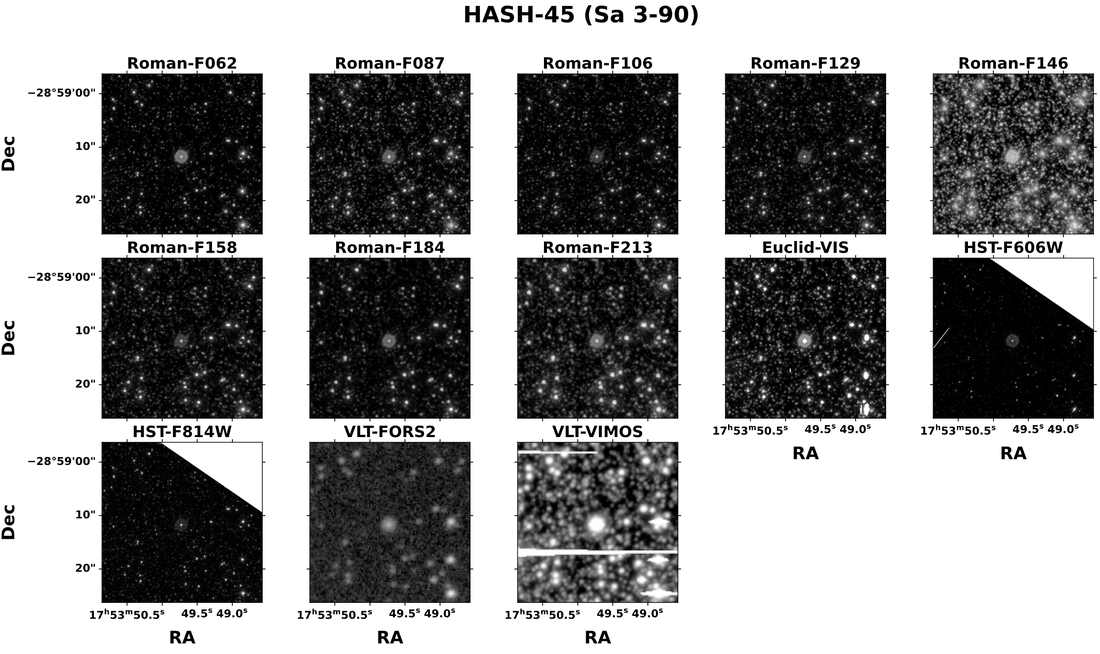}
\includegraphics[width=\textwidth]{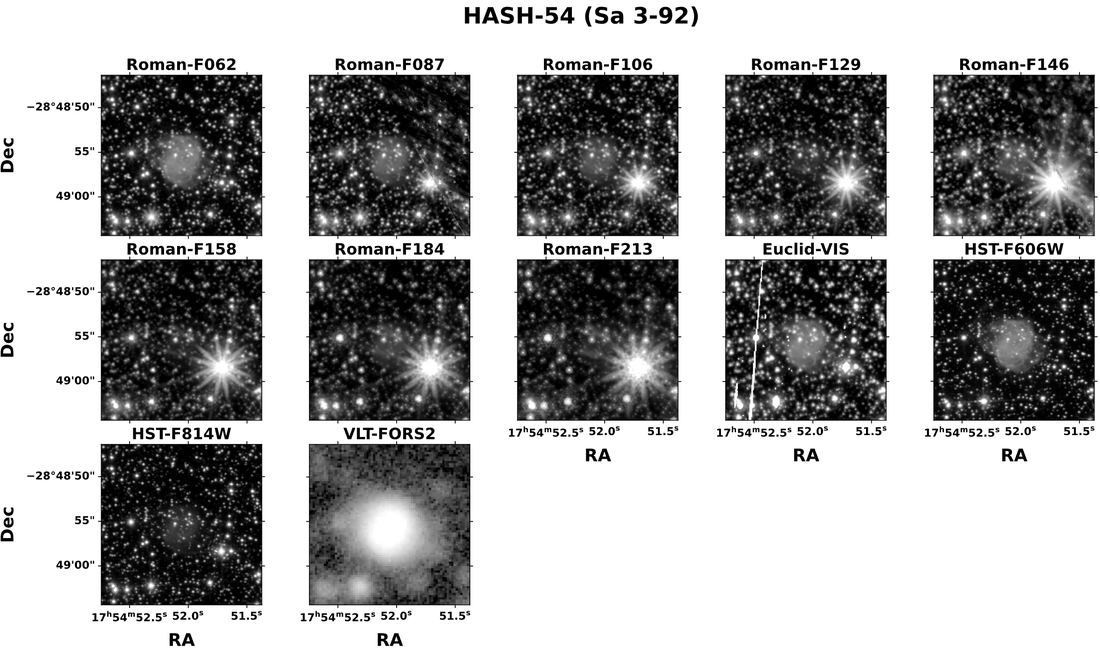}
\caption{Comparison of \hash~PNe as seen with different instruments and filters (continued).}
\end{figure*} 

\begin{figure*}[htbp!]
\ContinuedFloat
\centering
\includegraphics[width=\textwidth]{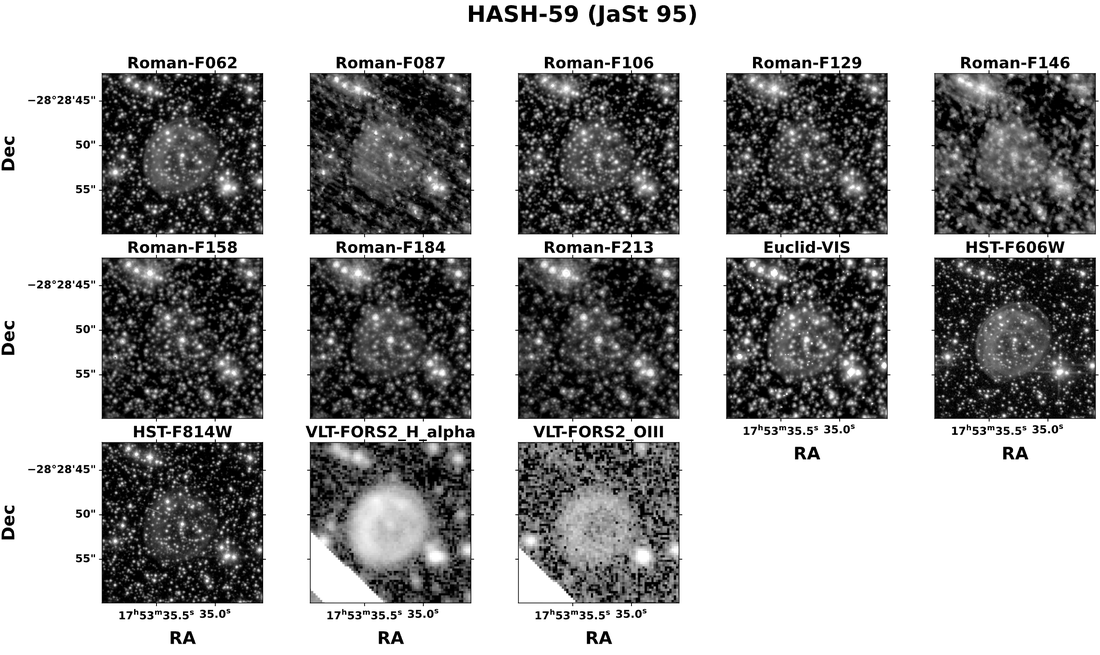}
\includegraphics[width=\textwidth]{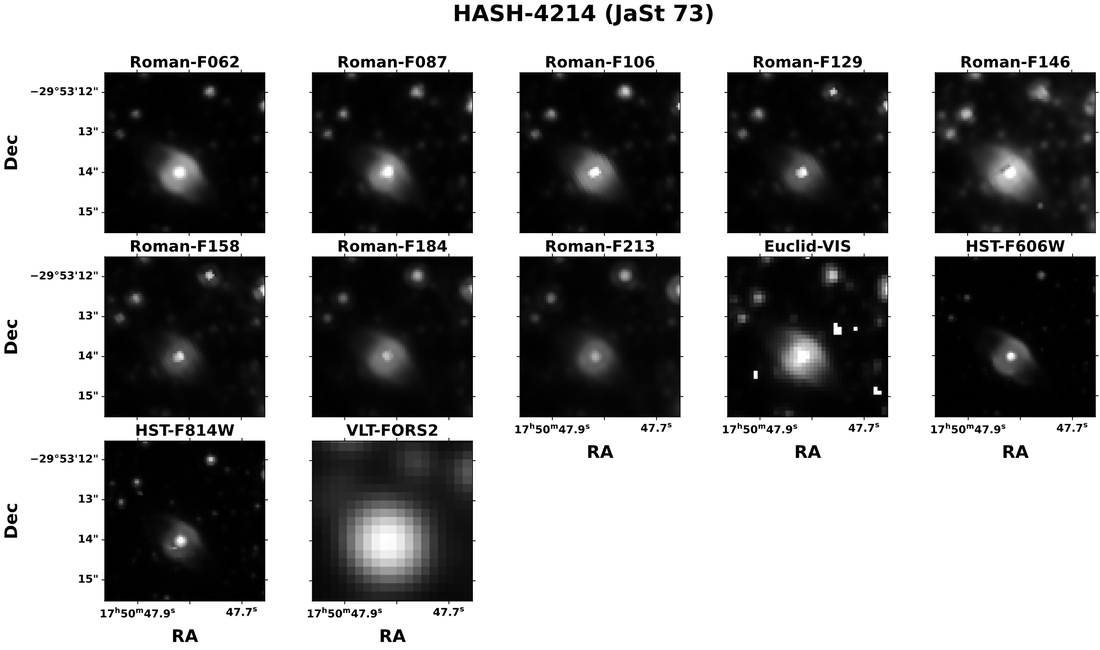}
\caption{Comparison of \hash~PNe as seen with different instruments and filters (continued).}
\end{figure*} 
\begin{deluxetable*}{lll}
\tabletypesize{\scriptsize}
\renewcommand{\arraystretch}{0.85}
\tablewidth{0pt}
\tablecaption{Representative multi-facility observational comparisons for HASH 31, 35, 45, 54, 59, and 4214 in Figure~\ref{fig:allpanel} \label{tab:roman-euclid-hst-vlt}}
\tablehead{
\colhead{Telescope and instrument} &
\colhead{Filter} &
\colhead{Exposure time /s}
}
\startdata
\cutinhead{HASH 31 (Al 2-Q)}
Roman WFI & F062, F106, F129, F158, F184 & 190 each (3 frames per filter) \\
  & F087 & 639 (9 frames) \\
  & F146 & 3,283 (47 frames) \\
  & F213 & 829 (12 frames) \\
Euclid VIS & VIS ($I_{\rm E}$) & 1,600 ($4\times400$) \\
HST ACS/WFC & F606W & 680 \\
  & F814W & 390 \\
VLT VIMOS & R & 119.996 \\
VLT FORS2 & R\_SPECIAL & 2.9965 \\
\cutinhead{HASH 35 (Bl 3-15)}
Roman WFI & F062, F106, F129, F158, F184 & 180.26 each (3 frames per filter) \\
& F087, F146 & 66.41 each \\
& F213 & 313.08 (5 frames) \\
Euclid VIS & VIS ($I_{\rm E}$) & 6,400 ($16\times400$) \\
HST ACS/WFC & F606W & 340 \\
& F814W & 50 \\
VLT FORS2 & H\_Alpha+83 & 29.995 \\
\cutinhead{HASH 45 (Sa 3-90)}
Roman WFI & F062, F106, F129, F158, F184 & 190 each (3 frames per filter) \\
  & F087 & 639 (9 frames) \\
  & F146 & 3,283 (47 frames) \\
  & F213 & 829 (12 frames) \\
Euclid VIS & VIS ($I_{\rm E}$) & 1,600 ($4\times400$) \\
HST WFC3/UVIS & F606W & 705 \\
  & F814W & 440 \\
VLT VIMOS & R & 119.993 \\
VLT FORS2 & R\_SPECIAL+76 & 0.9987, 0.9986 \\
  & R\_SPECIAL & 1.000 \\
\cutinhead{HASH 54 (Sa 3-92)}
Roman WFI & F062, F184 & 190 each (3 frames per filter) \\
  & F087 & 500 (7 frames) \\
  & F106, F129, F158 & 127 each (2 frames per filter) \\
  & F146 & 2,587 (37 frames) \\
  & F213 & 689 (10 frames) \\
Euclid VIS & VIS ($I_{\rm E}$) & 1,600 ($4\times400$) \\
HST ACS/WFC & F606W & 680 \\
  & F814W & 390 \\
VLT FORS2 & H\_Alpha+83 & 4.9977 \\
\cutinhead{HASH 59 (JaSt 95)}
Roman WFI & F062, F184 & 253 each (4 frames per filter) \\
 & F087 & 139 (2 frames) \\
 & F106, F129, F158 & 127 each (2 frames per filter) \\
 & F146 & 696 (10 frames) \\
 & F213 & 392 (6 frames) \\
Euclid VIS & VIS ($I_{\rm E}$) & 1,600 ($4\times400$) \\
HST ACS/WFC & F606W & 680 \\
 & F814W & 390 \\
VLT FORS2 & H\_Alpha+83 & 4.0095, 3.9996, 3.9989 \\
 & OIII+50 & 3.9985 \\
\cutinhead{HASH 4214 (JaSt 73)}
Roman WFI & F062, F184 & 190 each (3 frames per filter) \\
  & F087 & 639 (9 frames) \\
  & F106, F129, F158 & 127 each (2 frames per filter) \\
  & F146 & 3,283 (47 frames) \\
  & F213 & 829 (12 frames) \\
Euclid VIS & VIS ($I_{\rm E}$) & 1,600 ($4\times400$) \\
HST ACS/WFC & F606W & 680 \\
  & F814W & 390 \\
VLT VIMOS & R & 119.996 
\enddata
\tablecomments{Roman exposure times are rounded sums of nominal durations for detector frames whose footprints include each nebular position. Parentheses give the number of matched detector frames. These sums may differ from the effective exposure time in the released visit mosaics, and some matched archive frames lack Level 2 products. Euclid's 1,600 s is the sum of four 400 s exposures. The released image is a median. HST times are totals for the listed filter. VLT VIMOS images are calibrated. VLT FORS2 images are raw acquisition frames. The FORS2 H\_Alpha+83 narrowband filter encompasses H$\alpha$ and both [N II] emission lines at $\lambda\lambda6548,6583$. }
\end{deluxetable*}

\begin{longrotatetable}
\begin{deluxetable*}{rccllrrcllccl}
\setlength{\tabcolsep}{2pt}
\tablewidth{\textwidth}
\tabletypesize{\scriptsize}
\tablehead{
\colhead{ID} & 
\colhead{PNG} & 
\colhead{Name} & 
\colhead{RA} & 
\colhead{Dec} & 
\colhead{Maj.} & 
\colhead{Min.} & 
\colhead{EPA} & 
\colhead{CS RA} &
\colhead{CS Dec} &
\colhead{Morph.} &
\colhead{Revised} &
\colhead{Notes}\\
\colhead{} & 
\colhead{} & 
\colhead{} & 
\colhead{(J2000)} & 
\colhead{(J2000)} & 
\colhead{diam.} & 
\colhead{diam.} & 
\colhead{} & 
\colhead{(J2000)} &
\colhead{(J2000)} &
\colhead{class} &
\colhead{class} &
\colhead{}
}
\tablecaption{Roman PN catalogue \label{tab:romanPNe_landscape}}

\startdata
9 & 000.1$-$01.9 & JaSt 93 & 17:53:23.832 & $-$29:49:45.78 & 15.60 & 13.14 & \nodata & \nodata & \nodata & Es & \nodata & \nodata \\
11 & 000.1$-$01.1 & M 3-43 & 17:50:24.326 & $-$29:25:19.082 & 4.86 & 2.90 & 178 & 17:50:24.326 & $-$29:25:19.082 & E & Bsar & new CSPN \\
19 & 000.2$-$01.9 & M 2-19 & 17:53:45.622 & $-$29:43:46.34 & 26.29 & 13.25 & 110 & 17:53:45.63 & $-$29:43:46.90 & Bs & Earm & \nodata \\
26 & 000.4$-$01.9 & M 2-20 & 17:54:25.379 & $-$29:36:08.63 & 8.45 & 4.41 & 37 & 17:54:25.37 & $-$29:36:08.78 & B & Bsa & \nodata \\
28 & 000.4+01.1 & JaSt 36 & 17:42:25.121 & $-$27:55:36.41 & 4.61 & 2.99 & 43 & 17:42:25.116 & $-$27:55:36.491 & B & Bsa & new CSPN \\
31 & 000.5$-$01.6 & Al 2-Q & 17:53:25.106 & $-$29:17:09.15 & 8.15 & 7.66 & \nodata & 17:53:25.127 & $-$29:17:09.242 & R & Earm & possible new CSPN \\
34 & 000.6$-$01.0 & JaSt 77 & 17:51:11.506 & $-$28:56:26.16 & 3.37 & 3.34 & \nodata & \nodata & \nodata & E & Ea & barely visible \\
35 & 000.6$-$01.3 & Bl 3-15 & 17:52:36.050 & $-$29:06:39.60 & 11.98 & 4.84 & 72 & 17:52:36.054 & $-$29:06:39.777 & Bp & Bsa &  \\
41 & 000.7$-$00.8 & JaSt 74 & 17:50:46.764 & $-$28:44:35.37 & 3.43 & 3.24 &  \nodata & 17:50:46.771 & $-$28:44:35.330 & R & Erm & possible new CSPN \\
44 & 000.0$-$01.2 & JaSt 71 & 17:50:23.195 & $-$28:33:10.74 & 4.33 & 2.17 & 83 & 17:50:23.214 & $-$28:33:10.732 & R & Esa & new CSPN \\
45 & 000.8$-$01.5 & Sa 3-90 & 17:53:49.726 & $-$28:59:11.74 & 3.43 & 3.03 & \nodata & 17:53:49.727 & $-$28:59:11.736 & S & Rr & new CSPN \\
47 & 000.9+01.1 & JaSt 44 & 17:43:23.354 & $-$27:34:05.40 & 7.04 & 4.14 & 121 & \nodata & \nodata & Ea & Ear & barely visible \\
50 & 000.9$-$02.0 & Bl 3-13 & 17:56:02.782 & $-$29:11:16.65 & 4.24 & 4.05 & 31 & 17:56:02.784 & $-$29:11:16.683 & Ea & Bam &  \\
54 & 001.1$-$01.6 & Sa 3-92 & 17:54:52.060 & $-$28:48:55.98 & 6.60 & 6.27 & \nodata & 17:54:52.061 & $-$28:48:55.908 & S & Ea & possible new CSPN \\
59 & 001.2$-$01.2a & JaSt 95 & 17:53:35.294 & $-$28:28:51.22 & 10.70 & 9.00 & 147 & 17:53:35.280 & $-$28:28:51.079 & Rar & Rsr & HASH CSPN questionable \\
62 & 001.3$-$01.2 & Bl M & 17:53:47.167 & $-$28:27:18.07 & 4.21 & 3.90 & \nodata & 17:53:47.169 & $-$28:27:18.115 & Em & Rrm &  \\
63 & 001.3$-$01.0 & JaSt 89 & 17:53:06.6 & $-$28:18:11.16 & 7 & \nodata & \nodata & 17:53:06.661 & $-$28:18:11.204 & S & Eas & HASH CSPN incorrect\\
66 & 001.5$-$00.7 & K 6-17 & 17:52:08.729 & $-$28:02:17.66 & 3.91 & 3.72 & 29 & 17:52:08.727 & $-$28:02:17.692 & Ra & Bspam & overlapping multipolar structures \\
&&&&&&&&&&&&around new CSPN \\
70 & 001.6$-$01.3 & Bl Q & 17:54:34.883 & $-$28:12:43.66 & 4.80 & 3.88 & 3  & 17:54:34.877 & $-$28:12:43.722 & Er & Rarm & Round ring PN with faint oval halo, \\
&&&&&&&&&&&& new CSPN\\
77 & 001.7$-$01.6 & H 2-31 & 17:56:02.391 & $-$28:14:12.48 & 3.92 & 2.46 & 179 & 17:56:02.392 & $-$28:14:12.359 & E & Ba  & new CSPN \\
1294 & 358.9$-$00.7 & M 1-26 & 17:45:57.704 & $-$30:12:00.80 & 18.93 & 16.11 & 61 & 17:45:57.66 & $-$30:12:00.85 & Bamps & Bspam & \nodata \\
1303 & 359.1$-$01.7 & M 1-29 & 17:50:18.040 & $-$30:34:55.10 & 13.45 & 8.05 & 161 & 17:50:18.016 & $-$30:34:55.030 & E & Earm & possible bipolar, new CSPN \\
1309 & 359.3$-$00.9 & Hb 5 & 17:47:56.243 & $-$29:59:39.53 & 72.73 & 33.14 & 78 & \nodata & \nodata & Bmps & Bsp & \nodata \\
1312 & 359.3$-$01.8 & M 3-44 & 17:51:18.922 & $-$30:23:53.280 & 6.45 & 4.23 & 69 	 & 17:51:18.922 & $-$30:23:53.201 & B & Bsa & \nodata \\
1322 & 359.7$-$01.8 & M 3-45 & 17:52:05.961 & $-$30:05:14.22 & 6.19 & 6.07 & \nodata & 17:52:05.961 & $-$30:05:14.187 & R & Rsr & new CSPN \\
2061 & 000.1$-$01.7 & JaSt 85 & 17:52:48.910 & $-$29:41:59.03 & 15.12 & 15.12 & \nodata & \nodata & \nodata & Es & Erm & barely visible - enhanced image \\
&&&&&&&&&&&& shows boxy oval ring nebula but  \\
&&&&&&&&&&&&lots of stellar contamination\\
2066 & 000.3$-$01.6 & PHR J1752-2930 & 17:52:52.120 & $-$29:30:00.97 & 7.90 & 7.83 & \nodata & \nodata & \nodata & E & Ear & Only well seen in enhanced image	 \\
2082 & 000.9$-$01.0 & MPA J1751-2838 & 17:51:43.279 & $-$28:38:58.88 & 6.46 & 6.00 & \nodata & 17:51:43.298 & $-$28:38:58.641 & R & Es & Only well seen in enhanced image,\\
&&&&&&&&&&&& new CSPN \\
2087 & 001.0$-$01.9 & K 6-35 & 17:55:43.174 & $-$29:04:04.78 & 14.11 & 12.95 & \nodata & 17:55:43.12 & $-$29:04:03.80 & Ers & \nodata & barely visible,\\
&&&&&&&&&&&&current CSPN incorrect \\
2090 & 001.1$-$01.2 & JaSt 2-10 & 17:53:17.434 & $-$28:36:07.40 & 9.33 & 6.91 & 111 & \nodata & \nodata & E & E & barely visible, bright overlapping star \\
&&&&&&&&&&&&makes morph. class. diffcult \\
4180 & 358.6+00.7 & JaSt 16 & 17:39:22.647 & $-$29:41:46.04 & 7.03 & 3.50 & 128 & 17:39:22.657 & $-$29:41:45.934 & E & Bs & new CSPN \\
4184 & 359.6+01.0 & PBOZ 25 & 17:40:34.901 & $-$28:41:35.80 & 4.61 & 3.42 & 150 & \nodata & \nodata & S & Bsm & \nodata \\
4198 & 001.6+00.9 & JaSt 55 & 17:45:37.292 & $-$27:01:17.55 & 7.47 & 5.62 & 121 & \nodata & \nodata & B & Esam & Only well seen in enhanced image \\
4201 & 001.7+00.7 & PBOZ 14 & 17:46:44.065 & $-$27:03:24.92 & 4.54 & 3.64 & 90 & \nodata & \nodata & S & B & \nodata \\
4212 & 359.0$-$01.6 & RPZM 42 & 17:49:52.486 & $-$30:33:02.59 & 1.98 & 1.89 & \nodata & 17:49:52.486 & $-$30:33:02.655 & \nodata & Esa & new CSPN \\
4214 & 359.7$-$01.4 & JaSt 73 & 17:50:47.822 & $-$29:53:14.01 & 2.45 & 1.76 & 55 & 17:50:47.821 & $-$29:53:13.975 & S & Bsa & new CSPN \\
4215 & 000.1$-$01.2 & JaSt 75 & 17:50:48.002 & $-$29:24:43.64 & 2.55 & 1.92 & 16 & 17:50:48.003 & $-$29:24:43.507 & S & Bps & new CSPN \\
4216 & 359.7$-$01.7 & RPZM 43 & 17:51:48.804 & $-$30:02:33.77 & 5.76 & 3.78 & 136 & 17:51:48.812 & $-$30:02:33.827 & R & E & new CSPN \\
4225 & 001.6$-$01.0 & JaSt 90 & 17:53:17.7 & $-$28:04:32.70 & 5 & \nodata & \nodata & \nodata & \nodata & S & \nodata & barely visible \\
4231 & 001.6$-$01.1 & JaSt 97 & 17:54:13.298 & $-$28:05:16.62 & 9.01 & 5.18 & 91 & \nodata & \nodata & E & \nodata & barely visible \\
4475 & 000.0$-$00.9 & JaSt 67 & 17:49:28.026 & $-$29:20:47.94 & 2.56 & 1.82 & 163 & 17:49:28.021 & $-$29:20:47.868 & S & E & new CSPN \\
4476 & 359.5$-$01.3 & JaSt 68 & 17:49:50.803 & $-$30:03:11.02 & 4.02 & 2.25 & 97 & 17:49:50.804 & $-$30:03:11.044 & S & \nodata & possible new CSPN \\
4704 & 001.2+01.0 & K 5-33 & 17:44:29.935 & $-$27:20:40.05 & 2.48 & 2.27 & \nodata & 17:44:29.950 & $-$27:20:40.429 & S & B & new CSPN \\
8785 & 000.0$-$01.8a & JaSt 83 & 17:52:45.036 & $-$29:50:59.41 & 3.00 & 2.52 & \nodata & \nodata & \nodata & B & \nodata & barely visible \\
32354 & 001.2$-$00.9 & St 66 & 17:52:08.6 & $-$28:23:37.88 & 6 & \nodata & \nodata & 17:52:08.540 & $-$28:23:37.887 & S & \nodata & barely visible, new CSPN \\
\cutinhead{Morphological faint planetary nebulae}
15 & 000.0$-$01.0 & JaSt 69 & 17:50:10.003 & $-$29:19:04.98 & 14.00 & 7.22 & 101 & 17:50:09.980 & $-$29:19:05.763 & Ems & Erm & new CSPN \\
49 & 000.9$-$00.9 & JaSt 78 & 17:51:24.637 & $-$28:35:40.12 & 9.87 & 9.70 & \nodata & \nodata & \nodata & E & Ias & \nodata \\
71 & 001.6+00.1 & JaSt 63 & 17:48:46.188 & $-$27:25:36.84 & 10.00 & 7.49 & 90 & \nodata & \nodata & Ear & Ear &  \nodata \\
2055 & 000.0$-$01.8 & PHR J1752-2953 & 17:52:58.432 & $-$29:53:23.46 & 15.14 & 14.50 & 163 & \nodata & \nodata & Es & Rar & one-sided arc \\
2092 & 001.2$-$02.0 & JaSt 2-20 & 17:56:36.246 & $-$28:57:18.39 & 24.80 & 24.70 & \nodata & \nodata & \nodata & Rar & Rar & one-sided arc \\
2105 & 001.6$-$00.6 & Sab 44 & 17:51:55.680 & $-$27:48:02.88 & 25.00 & 20.92 & \nodata & \nodata & \nodata & Emps & Esa & \nodata \\
4187 & 359.8+01.0 & JaSt 2-3 & 17:41:09.456 & $-$28:27:54.59 & 5.35 & 5.25 & \nodata & \nodata & \nodata & E & Esa & \nodata \\
4235 & 001.6$-$01.5 & JaSt 2-16 & 17:55:22.877 & $-$28:20:09.56 & 5.66 & 5.52 & \nodata & \nodata & \nodata & R & Ear & \nodata \\
4455 & 358.7+00.4 & JaSt 26 & 17:40:33.435 & $-$29:46:14.12 & 10.13 & 9.61 & \nodata & \nodata & \nodata & S & Ba & likely bipolar \\
4458 & 359.5+00.8 & JaSt 31 & 17:41:27.852 & $-$28:52:51.50 & 7.05 & 5.70 & 164 & \nodata & \nodata & S & Esa & \nodata \\
4477 & 000.7$-$00.7 & JaSt 70 & 17:50:21.054 & $-$28:39:02.01 & 5.55 & 5.26 & \nodata & \nodata & \nodata & S & Esa/Bsa & unsure

\enddata
\end{deluxetable*}
\end{longrotatetable}

\section{AI PN Feature finder}
\begin{figure}
    \centering
    \includegraphics[width=0.8\linewidth]{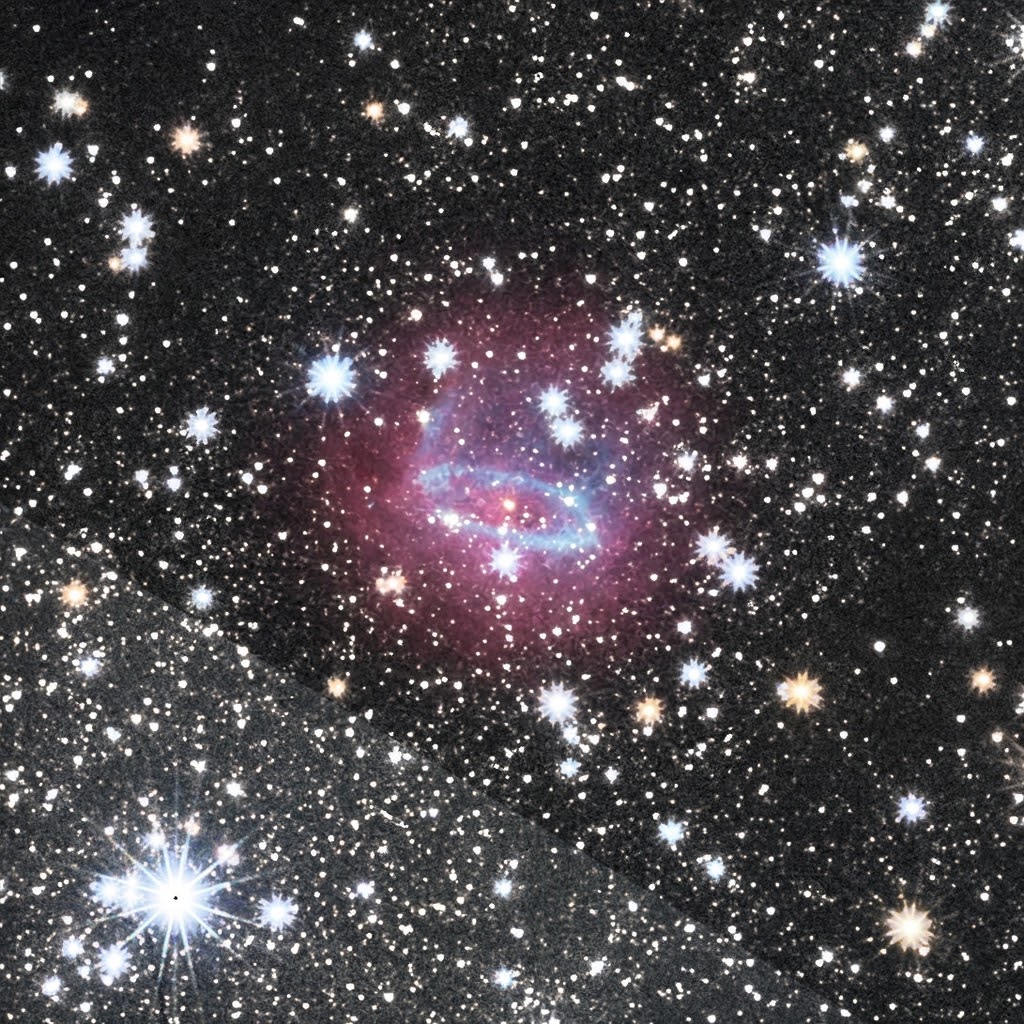}
    \caption{AI Assistant False Colorized image (60 $\times$ 60 arcsec) of HASH 15 (JaSt 69). The inner, highly elliptical,likely strongly inclined ring, is shown in blue with the diffuse surrounding gas in red-pink.}
    \label{ai}
\end{figure}

Here we briefly summerise the procedure  applied by using AI to find the faint, diffuse gas features of HASH 15 (JaSt 69) PN in the F062 filter. 
The Fits file cutout (60 $\times$ 60 arcsec) was first scaled by using Arcsinh(x) function to provide the best visual image of diffuse nebula features. These diffuse features were barely recognizable in the converted base data image file (TIFF or PNG format). The generated pic files were fed to AI (GEMINI  model in this case). AI was given the first task to colorize the image and then to colorize the faint halo pixels. The highly elliptical Blue ring (similar to PN WeBo 1) and red-pink diffuse features around it were found (Figure \ref{ai}). The blue ring was barely seen in the original image file. The red-pink diffuse feature was not recognizable and only revealed by GEMINI colorizing approach. AI was further instructed to enhance the diffuse feature-to-background contrast but this did not reveal any other diffuse features. AI was able to find the halo pixels of diffuse feature even when the diffuse features were not recognizable by visual inspection. 

\section{Discussion} \label{sec:discussion}

\subsection{Newly updated or uncovered CSPN}
The \hst\ style angular resolution and depth coupled with the wide field coverage of the preliminary 
\romanabbr\ $3\degree \times 3\degree$ Galactic bulge footprint with a highly accurate WCS, enables 
more accurate positions to be determined for some 7 HASH PNe with previously identified CPSN while putting 3 others in doubt. These 
data have also permitted 24 new CSPN candidates to be discovered. The updated and new CSPN J2000 
equatorial co-ordinates are listed in Table 2.

\subsection{Bulge population}

The concentration of known PNe towards the Bulge indicates that the majority of these objects are Bulge 
members. The confusion level of foreground disk PNe is estimated at 20\%\ \citep{Zijlstra1990}.  The 
distribution shown in Fig. \ref{fig:roman_footprint} indicates a lack of PNe within 0.5 - 1 degree of the 
Galactic plane in this region. This is caused by the foreground extinction which renders distant PNe 
undetectable. This deficit also indicates that the majority of the PNe towards the Bulge are indeed 
located at large distances.

For 31 PNe in this sample, there is a detection of a central star. For 23 of these, there is a 
counterpart in the Gaia DR4 catalogue. They are listed in Table \ref{tab:stars}, where the parallax is 
corrected for the parallax bias and 3-$\sigma$ upper limits are given if the corrected parallax is 
smaller than 3 times the error. No value is given if the parallax error is more than 1 mas, or if the 
measured parallax is below $-1$ mas.  DR4 is not sensitive enough in this region to reach the Bulge, but  
the majority have 3-$\sigma$ upper limits of 0.5 mas or less, consistent with Bulge membership.  Six 
stars have more accurate parallaxes. Of these, 4 have values consistent with the Bulge, and two are 
foreground, disk PNe: 1294 (M 1-26: 2.5 kpc) and 2087 (K 6-35: 0.8 kpc). The values are not accurate 
enough to determine a confusion rate, but are not inconsistent with the previous rate of 20\%. 

There are likely further PNe to be found in the \romanabbr\ images. This has not been the goal of this 
research but such studies should be encouraged.

\begin{deluxetable}{lccc}
\tabletypesize{\scriptsize}
\tablewidth{0pt}
\tablecaption{PN Central star candidates that have GAIA data. \label{tab:stars}}
\tablehead{\colhead{HASH id} & \colhead{GAIA DR4 ID} & \colhead{G magnitude} & \colhead{parallax}}
\startdata
15 & 4057224264723323264 & 19.75 & <0 \\
19 & 4056495151130724224 &  16.87 & 0.22 $\pm$ 0.07  \\
26 & 4056503259966429952 &  17.22 & $<$0.55 \\
31 & 4056562002274823424 &  20.8 & \nodata \\
35 & 4056579538679085952 &  19.28 & $<$1.3  \\
45 & 4056603178196321792 &  16.56 & $<$0.28  \\
50 & 4056540677880158208 &   18.07 & $<$0.77   \\
59 & 4057385514989465216 &  18.19 & $<$0.50  \\
62 & 4063378574972871680 &  18.02 & $<$0.30  \\
63 & 4063395960932807680 &  17.56 &  0.30 $\pm$ 0.083   \\
66 & 4063462034812184320 &  20.87 & \nodata\\
77 & 4062657913789180672 &  17.70  & 0.46 $\pm$ 0.147  \\
1294 & 4056786556015410816 &  12.65 &  0.391 $\pm$ 0.014      \\
1312 & 4056355822397882880 &  16.06 & 0.21 $\pm$ 0.036  \\
1322 & 4056389975989346816 & 17.69  & $<$0.46 \\
2087 & 4056546038066376192 &  16.99 & 1.26 $\pm$ 0.095  \\
4212 & 4055979892486570624 &  17.82 & $<$0.44  \\
4214 & 4056423373608448000 &  17.87 & $<$0.36  \\
4215 & 4057225531728185728 & 21.27 & \nodata\\
4216 & 4056393407631404416 &  18.06 & $<$0.56  \\
4476 & 4056426259830663168 &  20.63  &  \nodata \\
4704 & 4060777439619558528 &  18.68 & $<$0.78     \\
32354 & 4057436539233503104 & 17.88 & $<$0.90
\enddata
\end{deluxetable}

\subsection{Correcting Morphological Biases in the Galactic Bulge HASH PNe sample} \label{subsec:bias}

A major advantage of wide-field surveys is the reduced bias in the sample. Targeted observations are 
selected on prior knowledge and this can bias any results. Morphology is often used in selecting objects 
for study, and is therefore particularly affected by bias.  This wide field study can reduce such bias, 
although may not entirely remove it as the sample is based on previously discovered objects. 

Historically, statistical comparisons between Galactic bulge and disk PNe have suggested an 
apparent deficit of complex bipolar and multi-shell morphologies in the inner Galaxy. Our \romanabbr\ 
census demonstrates that this discrepancy is largely an observational artifact driven by distance 
($\sim 8$\,kpc) and atmospheric seeing impacting previous ground based imagery. Once observed at $\sim 
0\farcs1$ resolution, compact Galactic bulge PNe are shown to exhibit the same rich 
structural  diversity. This includes complex bipolar and multi-polar lobes, point-symmetric 
ansae, and equatorial rings seen in nearby Disk PNe \citep[e.g.,][]{Sahai2011}.

Table \ref{tab:romanPNe_landscape} lists both the previous and new
morphologies for the 56 PNe. In 7 cases we could not determine a morphology from the \romanabbr\ images. For the remainder, the primary class changed for 29 PNe.  The new list 
contains 7 Round, 27 Elliptical, 17 Bipolar, 1 Irregular and 3 Stellar objects. The Stellar class has diminished but 
not fully disappeared.  In percentages, (R E, B, I, S) amount to (13\%, 49\%, 31\%, 1\%, 5\%).  Elliptical and 
bipolar PNe are by far the most common. 

Sensitivity is a significant factor in distinguishing bipolar from elliptical nebulae. When excluding the faint PNe of the supplementary list, the percentages become (R E, B, I, S): 
(11\%, 43\%, 35\%, 0\%, 7\%). In this sample, about one-third of PNe are bipolar.

\subsection{Morphological Discussion} 
One assumption is that elliptical and bipolar nebulae require a source of angular momentum, which in 
older stellar systems such as the Bulge is likely to come from binary or large planetary companions. The 
binary hypothesis \citep{DeMarco2009} poses that binary systems are more likely to produce an observable 
PN. This hypothesis remains unproven, but the high proportion of B-class systems in our sample is 
notable, with the B-class being 1.8 times as frequent as in the disk-dominated sample of 
\citet{Pignata2026}, but the R-class half as frequent. The observed binary fraction among central stars of PNe is between 23\%\ and 36\%\ \citep{Csukai2025}.

In the Galactic disk the fraction of Bipolar PNe increases 
 with decreasing Galactic scale height \citep{Parker2006} so consequently are thought to emerge from 
younger, more massive progenitors \citep[e.g.,][]{Mellema1997}. These have higher binary fractions, but at ages less than 1 Gyr the stellar rotation may also remain important \citep[e.g][]{Kounkel2022} and play a role in shaping the ejecta. The overall proportion of round PNe in HASH is about $\sim$20\% and 
increases at larger heights above the plane. In HASH only a 10\% departure from a round form leads to an elliptical classification. Interestingly all 5 PNe in open clusters that all come from 
higher mass progenitors are Type I bipolar PNe \citep[e.g.,][]{Fragkou2022, Fragkou2026}. 

In an older stellar population, PNe will mainly come from lower-mass progenitors. Lower-mass stars have 
lower binary fractions and the increase in round PNe seen above the mid plane supports this. The age 
distribution of Bulge stars is under discussion and the morphological mix reported here adds to this. 
There is evidence that the stars here are old \citep{Ortolani1995, Surot2019} but there is also 
contrasting evidence for a significant population of much younger stars e.g. \citep{Bensby2017, 
Catchpole2016, Gesicki2014}. The younger Bulge population may be located closer to the plane, and the older 
population further out \citep{Bensby2017, Nie2026}. If correct, the current PN sample is located close to 
the plane and certainly within $\pm3~degrees$ and may contain a larger fraction of younger progenitors. 

\subsection{Near-Infrared Tracers and Dust Penetration} \label{subsec:nir}
Because \romanabbr's WFI filters sample the $1$--$2\,\mu$m window, the imagery captures both ionized 
hydrogen recombination lines (e.g., Balmer-$\alpha$, Paschen-$\beta$, Brackett-$\gamma$) and shock-
excited ro-vibrational molecular hydrogen (\htwo) transitions, alongside any warm dust continuum. In 
several heavily reddened PNe, \romanabbr\ reveals dense equatorial dust tori that obscure the central 
waist in optical \hst\ or \vlt\ \ha\ frames as can be seen for HASH-35 (Bl 3-15) in Fig.~\ref{fig:allpanel}.

\subsection{Implications for the PNLF and Statistical Distances} \label{subsec:pnlf}
Accurate angular radii and the clean removal of superimposed field stars directly impact empirical 
distance indicators, such as the \ha\ surface brightness--radius ($S_{\text{H}\alpha}$--$r$) relation 
\citep{Frew2016}, as well as integrated flux measurements used in the PN Luminosity Function (PNLF) 
studies, e.g. \citet{Ciardullo1989} and  \citet{Ciardullo2022}. The revised dimensions in 
Table~\ref{tab:romanPNe_landscape} provide essential spatial priors for re-extracting uncontaminated photometry 
from ground-based integral field spectroscopy (e.g., VLT/MUSE).

\section{Summary and Future Work} \label{sec:summary}
We have conducted the first systematic examination of all 76 confirmed Galactic PNe falling within the 
$3\degree \times 3\degree$ central Galactic bulge public release field of the \romanfull. Our primary 
conclusions are summarized as follows:
\begin{enumerate}
\item \textbf{Complete Benchmark Census:} We extracted multi-band \romanabbr\ WFI cutouts for every 
confirmed HASH PN in the footprint, providing updated J2000 coordinates, angular dimensions, and 
morphological classifications. Only 56  out of the 76 ($\sim74\%$) confirmed PNe that fall within the \romanabbr\ 
Galactic centre footprint are visible (45 seen in multiple filters and 11 in only one or at most 2 filters). The rest are too faint, having been previously uncovered from a 
deep narrow-band [SIII] emission line survey of the region.
\item \textbf{Resolution of Compact PNe:} \romanabbr's spatial resolution and NIR sensitivity resolve 
fine-scale bipolar, elliptical, and ring structures in dozens of compact Bulge PNe previously 
classified as star-like (`S') in ground-based surveys leading to major re-classifications of basic class and allowing second level `sparm' classifiers to be added.
\item \textbf{Updated known and newly identified CSPN co-ordinates}: The depth, resolution and multi-
band colour information available for Galactic bulge HASH PNe has enabled improved CSPN co-ordinates to 
be determined for 7 PNe while also  uncovering 24 new CSPNe candidates (marked with blue pointers in 
the Roman PNe image atlas).
\item \textbf{Validation Against \hst,\ Euclid and VLT:} Direct comparisons confirm that \romanabbr\ 
matches \hst\ in structural fidelity while offering superior dust penetration and wide-field efficiency 
over ground-based \vlt\ observations while having a superior PSF to Euclid though broadly comparable 
for resolved sources.
\item \textbf{HASH Database Integration:} All updated imagery, moprhological classifications, amgular size measurements, CSPN identifications and positions have 
been ingested into the public HASH PN database for immediate community access.
\end{enumerate}
In the second phase of this programme, we will exploit the full depth and wide-field coverage of these 
$3\degree \times 3\degree$ \romanabbr\ mosaics to examine and characterise all `L' Likely and `P' 
Possible HASH PNe and new Galactic bulge candidates already in HASH (paper in preparation). We will then also 
conduct a systematic, blind search for previously undiscovered, heavily obscured Galactic Bulge PNe 
that escaped detection in optical surveys, followed by targeted NIR and optical spectroscopic 
confirmation.
\begin{acknowledgments}
AR thanks the UGC for support under a GRF grant. QAP thanks the Hong Kong Research Grants Council for 
GRF research support under grants 17326116 and 17300417. Z.T. thanks Q.A.P. for supervision and a 
research assistant position. This research has used the HASH PN database, hosted by the Laboratory for 
Space Research at the University of Hong Kong. PSP acknowledges support from the HKU-ITSP(ITS/001/24SC) 
project. This research also used archival observations from the NASA/ESA \textit{Hubble Space 
Telescope} and the European Southern Observatory (ESO) Science Archive Facility. 
This work is based in part on observations made with the \texttt{NASA Nancy Grace Roman Space 
Telescope}. The data were obtained from the \texttt{Mikulski Archive for Space Telescopes at the Space 
Telescope Science Institute}, which is operated by the Association of Universities for Research in 
Astronomy, Inc., under NASA contract NAS~5-26555 for Roman. These observations are associated with the 
Galactic Bulge Time Domain Survey, PID 1420. This work has made use of the Quick Release 2 (Q2) data 
from the Euclid mission of the European Space Agency (ESA). This research has made use of the NASA/IPAC 
Infrared Science Archive, which is funded by the National Aeronautics and Space Administration
and operated by the California Institute of Technology. Based on observations collected at the European 
Southern Observatory under ESO programmes 093.D-0038(A), 095.D-0270(A), 097.D-0845(A), and 099.D-0730(A) 
for FORS2 and 087.D-0596(B) and 091.D-0062(C) for VIMOS.
\end{acknowledgments}

\begin{contribution}
Q.~A.~P was responsible for the research idea, preliminary manuscript preparation, general supervision, 
direction, vetting, editing, and oversight. A.~A.~Z contributed the research idea and vetting; A.~R., 
S.~S., Z.~T., P.~S.~P., and H.~Y. contributed to data extraction, analysis, figures, table preparation, 
HASH data ingestion and manuscript preparation. 
\end{contribution}

\facilities{MAST-STScI \citep{2026PASP..138c4502S}, Roman (WFI), HST (WFC3, WFPC2), VLT:Yepun (MUSE), 
VLT:Antu (FORS2), VLT:Yepun (HAWK-I), Euclid} \software{Astropy \citep{Astropy2022}, DS9 
\citep{Joye2003}, Topcat \citep{Taylor2005}}

\appendix
\section{Atlas of \textit{Roman} Galactic Bulge Planetary Nebulae} \label{app:atlas}
\begin{figure*}[ht!]
\centering
    \includegraphics[width=\linewidth]{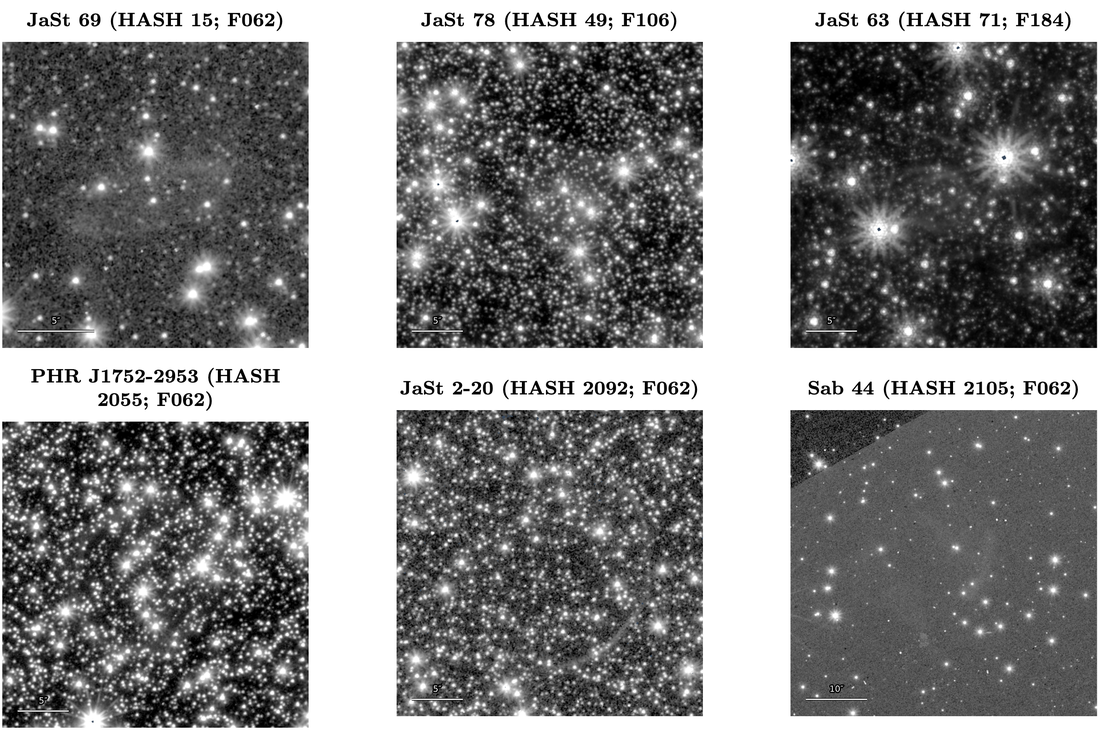}
    \includegraphics[width=\linewidth]{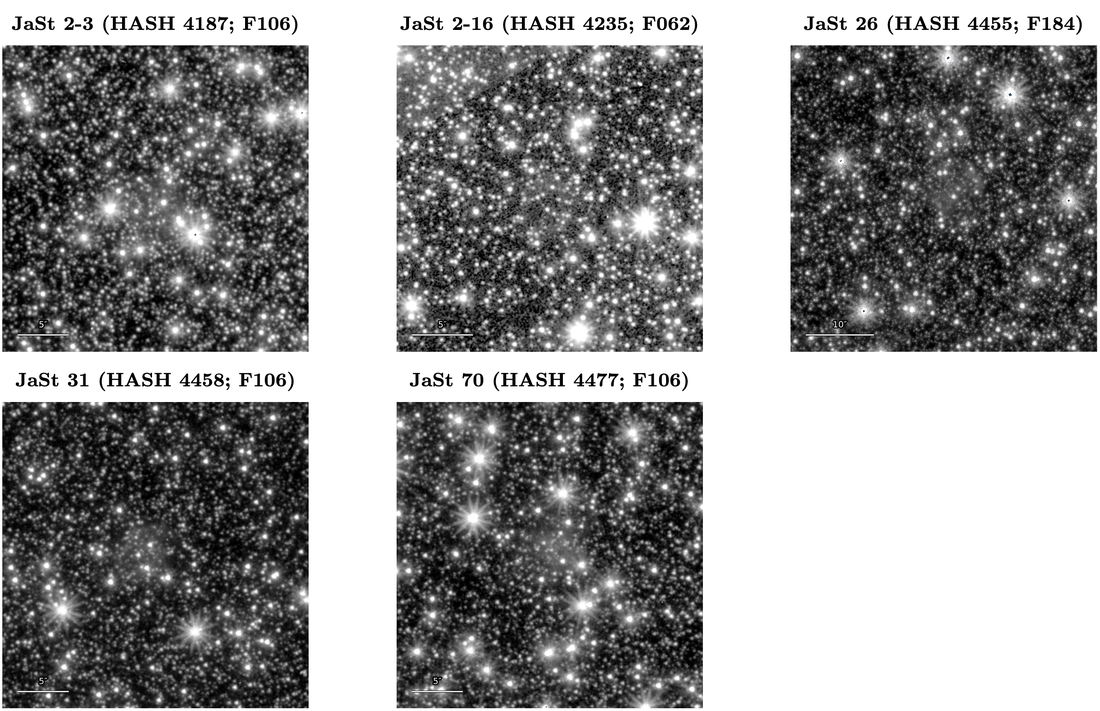}

\caption{Gray scale image from the best Roman filter that reveals the presence and morphological features of an additional 11 faint PNe. A variable angular scale is given for each image in the bottom left hand corner.}
\label{fig:atlas_B}
\end{figure*}

Figs~\ref{fig:longfig} and \ref{fig:atlas_B} show false-colour multi-filter composites and  gray scale single filter images images of planetary nebulae constructed from the available Roman filters.
A logarithmic stretch with strength 300 was applied to enhance
faint nebular structures in the false-colour exmples.

Orange markers indicate central-star positions from the HASH catalogue, while blue markers indicate 
newly identified or revised central-star positions. Many JaSt PNe have no obvious nebular detection in 
any Roman filter. This is because the JaSt was a narrow band NIR survey covering two prominent [SIII] 
PNe emission lines intended to hunt for PNe in heavily obscured regions towards the Galactic centre to 
which optical bandpasses are not sensitive and only the F106 Roman filter partially covers.

The colours chosen for each filter in Fig~\ref{fig:longfig} are shown in Tab.~\ref{tab:roman_filters}.\\
\begin{deluxetable}{ccc}
\tablecaption{Roman Space Telescope filters and their
corresponding display colours.\label{tab:roman_filters}}
\tablehead{
\colhead{Roman Filter} &
\colhead{Approx. Wavelength ($\mu$m)} &
\colhead{Display Colour}
}
\startdata
F062 & 0.62 & Violet-blue \\
F087 & 0.87 & Blue \\
F106 & 1.06 & Cyan \\
F129 & 1.29 & Green \\
F146 & 1.46 & Yellow-green \\
F158 & 1.58 & Yellow-orange \\
F184 & 1.84 & Orange-red \\
F213 & 2.13 & Red \\
\enddata
\tablecomments{Display colours represent the mapping
used for the false-colour composite images rather
than the actual observed wavelengths.}
\end{deluxetable}

\clearpage 
\begin{figure*}[ht!]
\centering
    \centering
    \includegraphics[width=\linewidth]{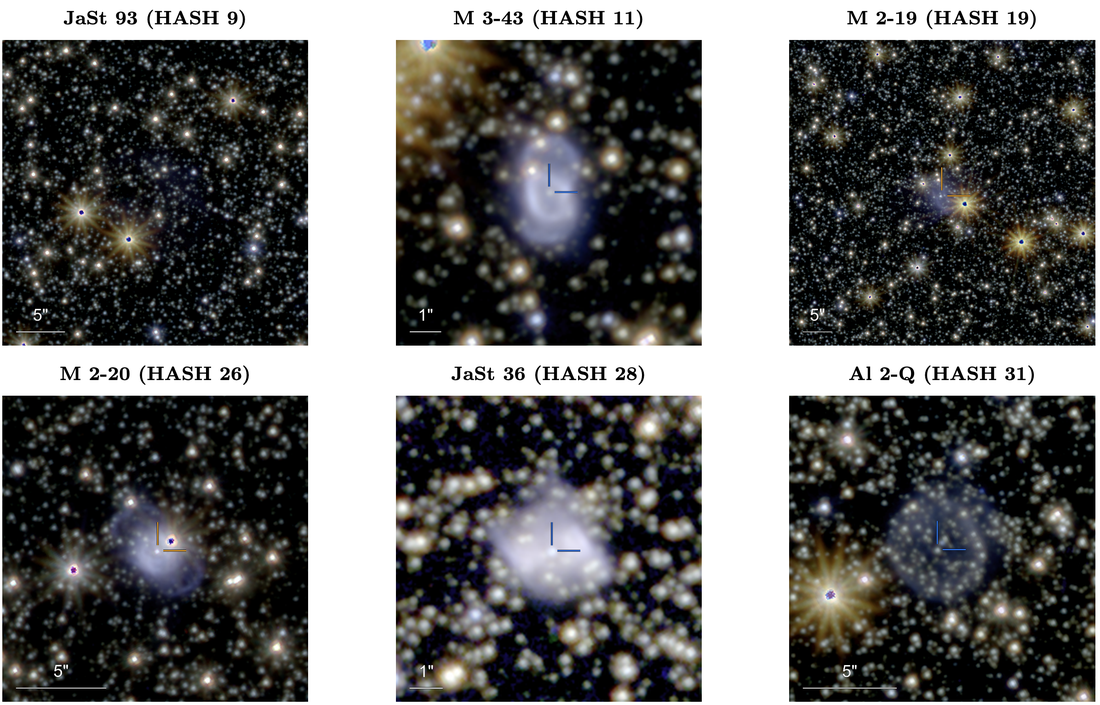}\\
    \includegraphics[width=\linewidth]{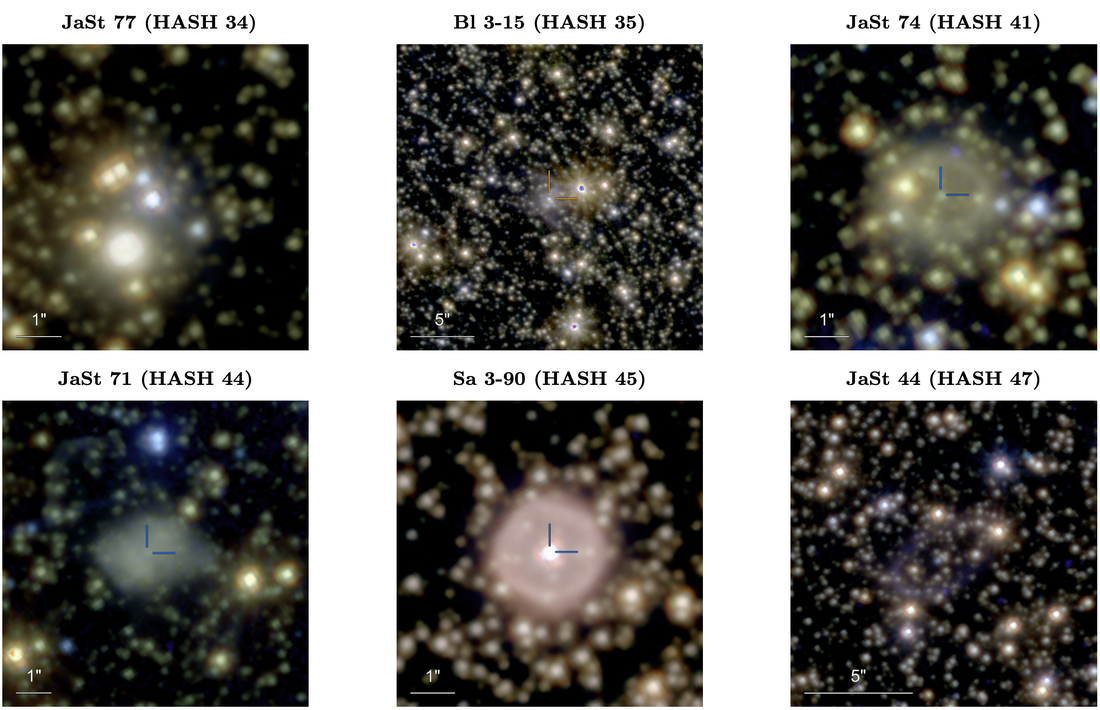}
\caption{False-colour composites of planetary
nebulae constructed from the available Roman filters.}
\label{fig:longfig}
\end{figure*}

\begin{figure*}[ht!]
\ContinuedFloat
\centering
    \includegraphics[width=\linewidth]{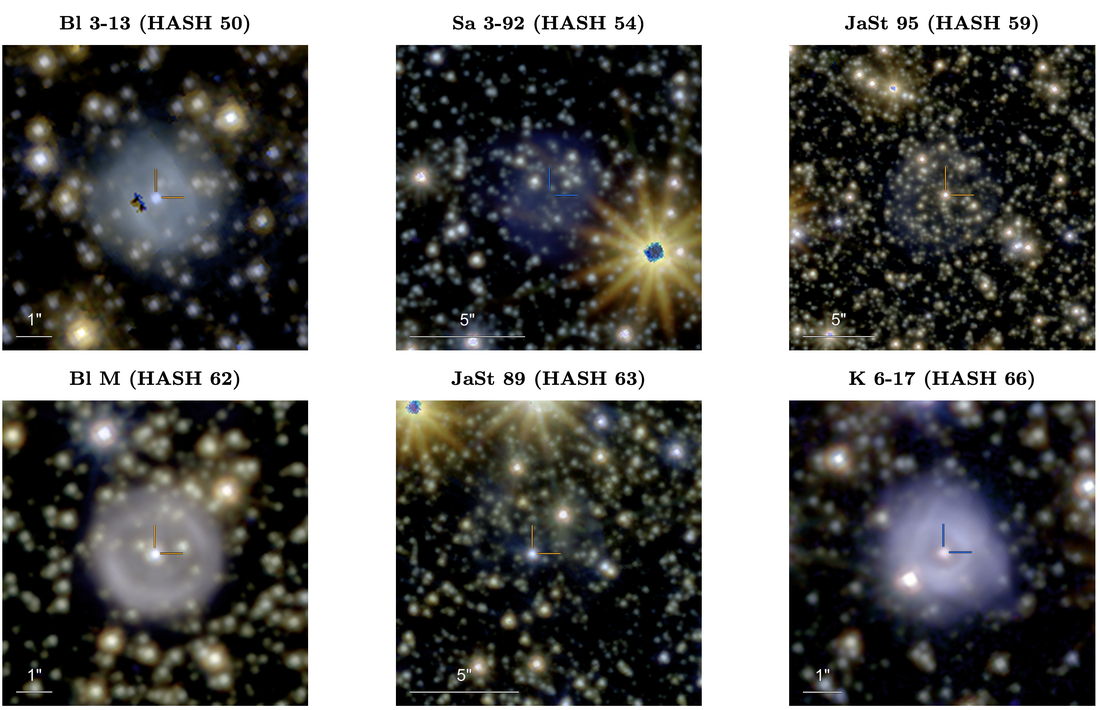}\\
\includegraphics[width=\linewidth]{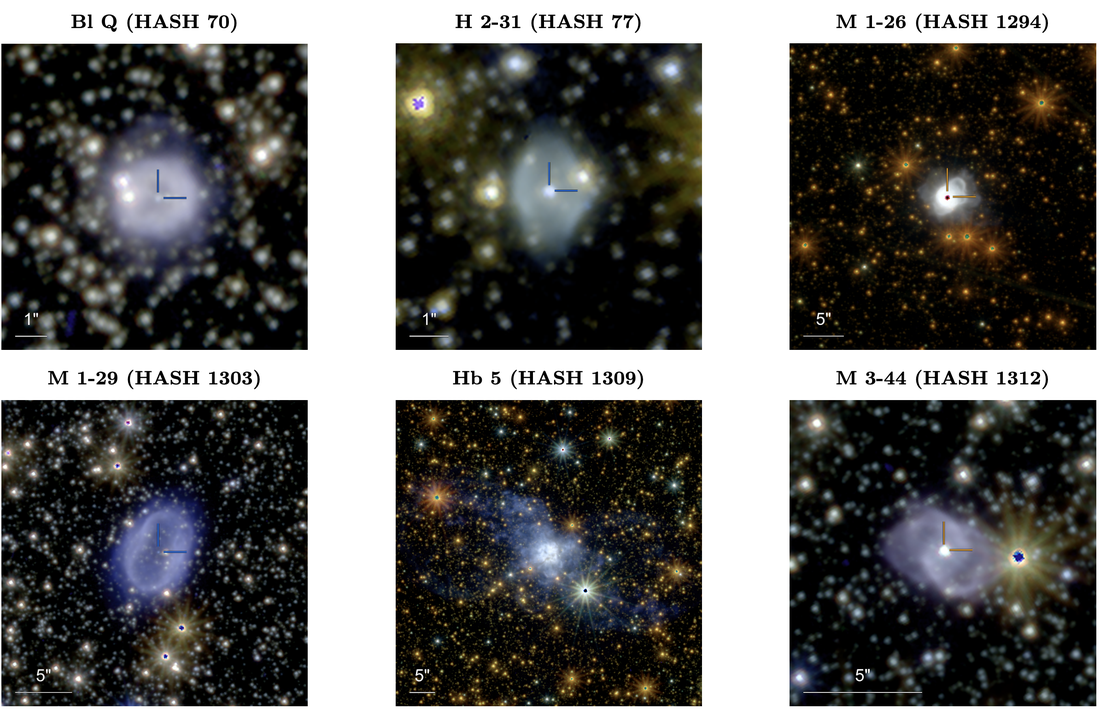}

\caption{False-colour composites of planetary
nebulae constructed from the available Roman filters (continued).}
\end{figure*}

\begin{figure*}[ht!]
\ContinuedFloat
\centering
\includegraphics[width=\linewidth]{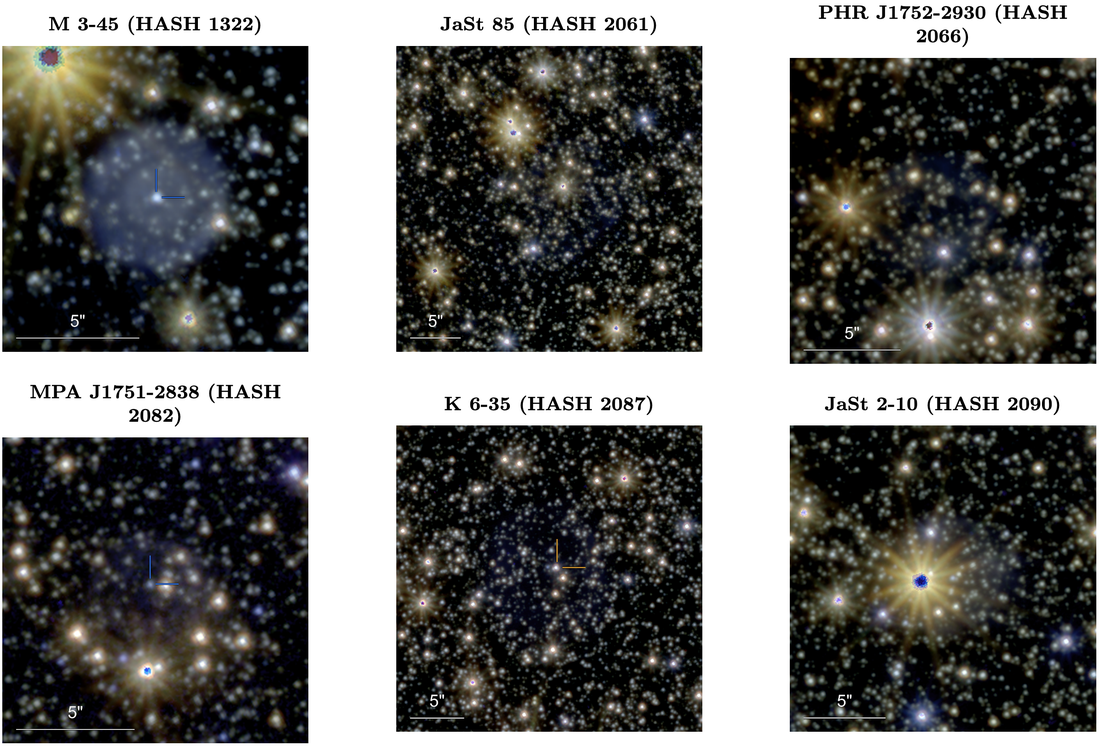}\\
\includegraphics[width=\linewidth]{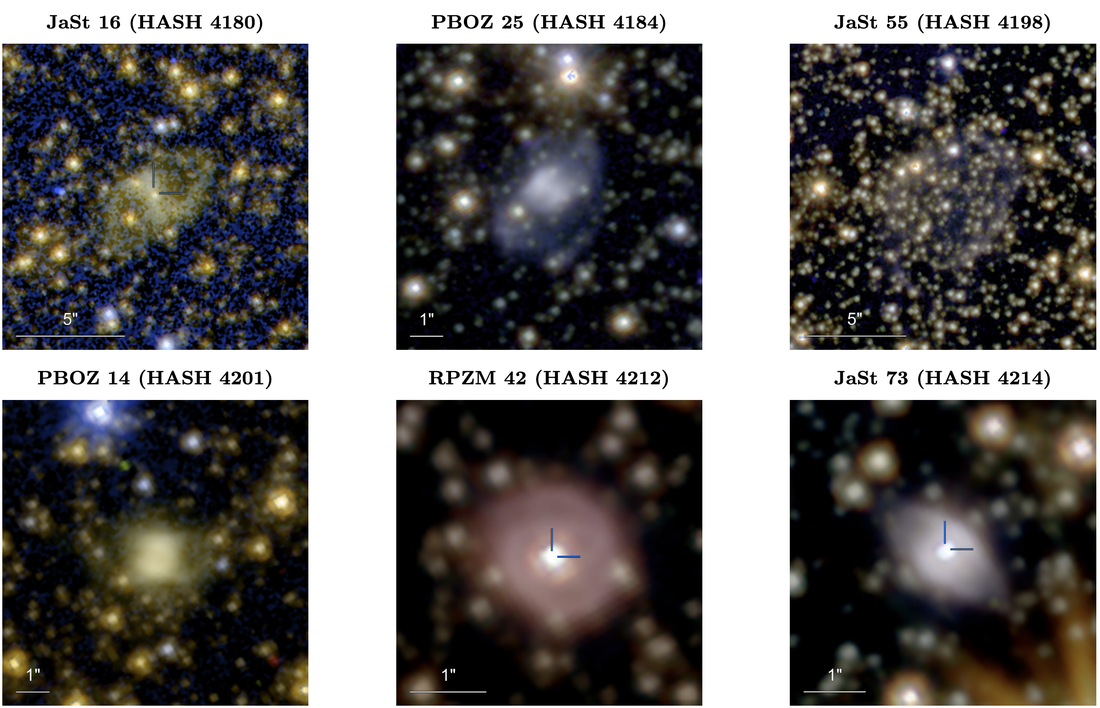}
\caption{False-colour composites of planetary
nebulae constructed from the available Roman filters (Continued)}
\end{figure*}

\begin{figure*}[ht!]
\ContinuedFloat
\centering
\includegraphics[width=\linewidth]{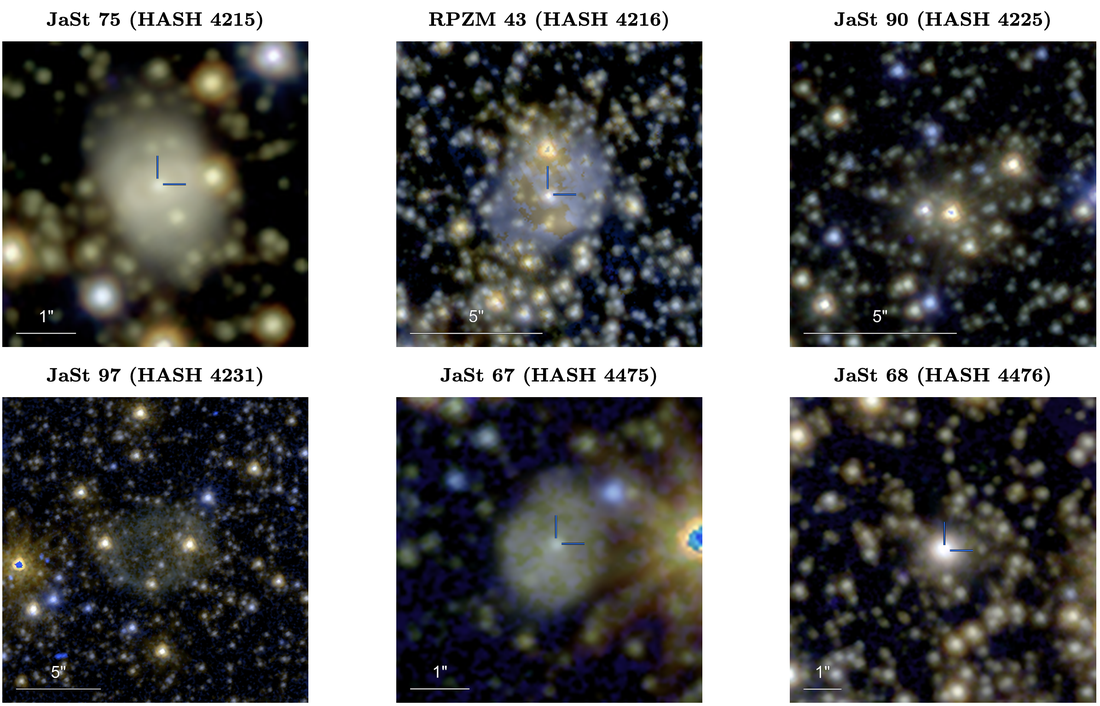}\\
\includegraphics[width=\linewidth]{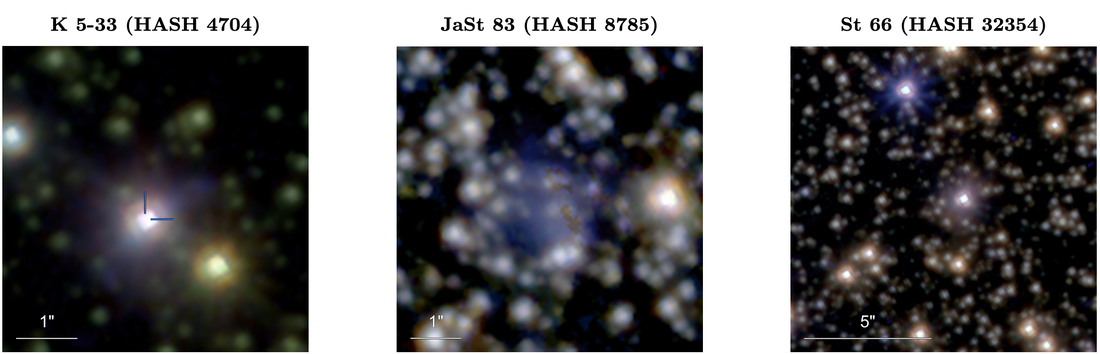}
\caption{False-colour composites of planetary
nebulae constructed from the available Roman filters (Continued).}
\end{figure*}

\bibliography{references}{}
\bibliographystyle{aasjournalv7.1}

\end{document}